\RequirePackage[T1]{fontenc}
\documentclass[conference,10pt,letterpaper]{IEEEtran}
\usepackage{times}
\usepackage{graphicx}
\usepackage{booktabs,array,multirow}
\usepackage{amsmath,amssymb}
\usepackage{booktabs}
\usepackage{array}
\usepackage{xcolor}
\usepackage{fontawesome}
\usepackage{tabularx}
 
\usepackage{colortbl}

\usepackage{pifont}

\newcommand{\cmark}{\ding{51}}
\newcommand{\xmark}{\ding{55}}
\newcommand{\pmark}{\faCircleO}
 \usepackage{xspace}
\newcommand{\sysname}{\textsf{MICE}\xspace}
\usepackage{tikz}
\definecolor{circleblue}{RGB}{45,105,155}
\definecolor{circlegray}{RGB}{175,180,185}

\usepackage[most]{tcolorbox}
\usepackage{listings}
\usepackage{algorithm}
\usepackage[dvipsnames]{xcolor}
\definecolor{codebg}{RGB}{248,249,250}
\newtcolorbox{insightbox}{
    colback=yellow!3,
    colframe=green!45!black,
    boxrule=0.6pt,
    arc=2pt,
    left=6pt,
    right=6pt,
    top=4pt,
    bottom=4pt,
    before skip=5pt,
    after skip=8pt
}
\usepackage{algpseudocode}
\usepackage{cite}
\usepackage{xurl}
\usepackage[hidelinks]{hyperref}
\DeclareUnicodeCharacter{2032}{\ensuremath{^\prime}}
\hypersetup{
    pdftitle={Uncovering Device-Effect Authorization Inconsistencies in MCP-Based IoT Systems},
    pdfauthor={Boyang Ma, Jinku Li, Ming Li, Jiasi Weng, Yue Zhang}
}

\definecolor{RiskBlue}{RGB}{59,104,151}
\definecolor{DSBlue}{HTML}{557FA6}
\definecolor{OSGreen}{HTML}{529887}
\definecolor{ALOrange}{HTML}{CA985C}

\newcommand{\bubble}[2]{%
    \begingroup
    \pgfmathsetmacro{\intensity}{20+0.8*#2}%
    \makebox[1.2em][c]{%
        \ifdim#2pt=0pt\relax
            \textcolor{gray!20}{\faCircle}%
        \else
            \textcolor{#1!\intensity}{\faCircle}%
        \fi
    }%
    \makebox[3em][r]{#2\%}%
    \endgroup
}
\title{Uncovering Device-Effect Authorization Inconsistencies in MCP-Based IoT Systems}
\author{
\IEEEauthorblockN{
Boyang Ma\IEEEauthorrefmark{1},
Jinku Li\IEEEauthorrefmark{2}\IEEEauthorrefmark{3},
Ming Li\IEEEauthorrefmark{4},
Jiasi Weng\IEEEauthorrefmark{4}, and
Yue Zhang\IEEEauthorrefmark{1}}
\IEEEauthorblockA{
\IEEEauthorrefmark{1}Shandong University \quad
\IEEEauthorrefmark{2}Xidian University \quad
\IEEEauthorrefmark{3}Xi'an Aegiston Technology Co., Ltd\\
\IEEEauthorrefmark{4}Guangzhou University\\
boyangma@sdu.edu.cn, jkli@xidian.edu.cn, limjnu@gmail.com,\\
wengjiasi@gmail.com, zyueinfosec@gmail.com}
}
\begin{document}
\maketitle
\raggedbottom
\begin{abstract}
The Model Context Protocol (MCP) enables large language
model (LLM) agents to interact with Internet of Things (IoT)
devices through standardized tools. However, authorizing tool
invocations does not necessarily authorize their resulting
device effects. Discrepancies in execution paths, operation
semantics, and authorization states may produce unauthorized
effects, a problem we term \emph{device-effect authorization
inconsistency}. We present \sysname{}, an automated detection
framework that recovers tool-to-device execution paths,
constructs policy-driven stateful test scenarios, and
independently validates observed device effects against
authorization policies. Evaluated on 98 benchmark specimens
spanning eight authorization issue families, \sysname{} detects
all 48 constructed defects without false positives. We further
investigate 1,616 candidate GitHub repositories, successfully
process 1,524, identify 349 potentially vulnerable repositories,
and conduct case studies of real-world BLE and MQTT
implementations. Our MQTT experiments reveal that device data
may remain accessible beyond requested collection windows and
retained commands may reach subsequently connected devices.

\end{abstract}
\begin{IEEEkeywords}
Model Context Protocol, LLM agents, Internet of Things,
authorization, security analysis
\end{IEEEkeywords}
 \section{Introduction}

Large language model (LLM) agents are rapidly evolving
from information-processing systems into autonomous
systems capable of interacting with the physical world.
The emergence of the Model Context Protocol
(MCP)~\cite{mcpspec} further accelerates this transition
by providing a standardized interface through which
agents discover and invoke external tools. Recent studies
have begun to characterize the resulting ecosystem and its
security boundaries~\cite{Lin_2025,317937,Zhao_2026}.
By integrating
heterogeneous device interfaces, such as Home Assistant,
MQTT, Bluetooth Low Energy (BLE), and Modbus,
MCP servers enable agents to perform a wide range of
Internet of Things (IoT) operations, from monitoring
environmental conditions and controlling household
appliances to configuring industrial equipment.
While this integration substantially extends the
capabilities of LLM agents, it also introduces security
risks whose consequences extend beyond the digital
domain to physical environments.

A fundamental security requirement in MCP-based IoT
systems is that agents should operate devices only
within their granted authorization boundaries.
Existing authorization mechanisms can restrict access
to MCP servers, individual tools, or invocation
arguments~\cite{B_hler_2026,Luo_2026}. However, these mechanisms operate at
different abstraction layers from the underlying
device operations. An MCP tool may encapsulate
multiple device functionalities, resolve device targets
dynamically, or establish persistent interactions
through external communication infrastructures.
Consequently, \emph{authorizing an MCP tool invocation
does not necessarily authorize all device effects
induced by its execution}. This distinction is
particularly important in IoT systems, where an
apparently legitimate tool invocation may result in
sensitive data exposure, unauthorized device
modification, or unintended physical operations.

Consider an agent authorized to control the power
state of a smart lamp and preview its configurations
within a limited period. Although a dedicated
lighting tool may correctly enforce these restrictions,
an alternative generic control tool may access the
same underlying device functionality without equivalent
authorization checks. Furthermore, an operation
advertised as a configuration preview may actually
modify device states, while a permitted invocation may
register a scheduled operation that executes after
the agent's authorization expires. In each case,
the invocation may be permitted at the MCP layer,
yet its underlying device effects exceed the granted
authorization~\cite{Jia_2021,Jia_2020,Sadeghi_2018}.

We refer to this security problem as
\emph{device-effect authorization inconsistency},
which manifests in three forms:
(1) \textit{Device Scope Inconsistency}, where
alternative execution paths or dynamic resource
resolution expose devices or resources beyond the
authorized scope;
(2) \textit{Operation Semantics Inconsistency}, where
the actual device effects exceed the permitted
operation semantics; and
(3) \textit{Authorization Lifetime Inconsistency},
where device interactions persist beyond their
authorized lifetimes.
These inconsistencies reveal a fundamental mismatch
between the abstraction at which authorization
decisions are made and the abstraction at which
their security consequences materialize.

Automatically detecting such inconsistencies is
challenging for three reasons.
First, heterogeneous MCP tools may expose the same
device functionality through different execution
paths, making isolated tool-level analysis insufficient
to identify inconsistent authorization enforcement~\cite{236366,Alhanahnah_2020}.
Second, authorization violations may depend on
runtime state transitions, such as permission
revocation, expiration, or changes in device group
membership, rather than individual invocation
arguments alone.
Third, tool descriptions and execution responses do
not necessarily reflect actual device effects.
For instance, a tool may report an execution failure
after issuing a device command, while an MQTT
publication may represent either information exchange
or physical actuation depending on its application
semantics. Therefore, detecting authorization
violations requires analyzing execution paths,
exercising policy-relevant states, and independently
validating underlying device effects. Related IoT systems
use runtime policy enforcement and physical-interaction
discovery to connect executions with device behavior~\cite{Celik_2019,Ding_2021}.

To address these challenges, we present \sysname{},
an automated framework for detecting device-effect
authorization inconsistencies in MCP-based IoT
systems. The key insight of \sysname{} is to connect
tool-level execution paths with device-level effects
through a shared authorization policy.
Specifically, \sysname{} consists of three components.
\textit{EffectGraph} recovers execution paths from
MCP tool entry points to underlying device operations
and identifies authorization-related checks along
these paths.
\textit{ScenarioForge} translates authorization
constraints into stateful test scenarios, exercising
alternative execution paths and policy-relevant
state transitions.
Finally, \textit{EffectOracle} independently observes
backend operations, normalizes heterogeneous device
events into semantic effects, and determines whether
these effects violate the applicable authorization
policy.
By combining static analysis with stateful execution
and independent effect validation, \sysname{}
distinguishes actual authorization violations from
potential weaknesses inferred solely from source code.

We evaluate \sysname{} on a controlled benchmark
of 98 MCP server specimens covering eight
authorization-related issue families.
\sysname{} successfully detects all 48 constructed
authorization defects without false positives,
achieving 100\% precision and recall on the benchmark.
In contrast, static-only analysis achieves a precision
of 48.5\% and a recall of 66.7\%.
Removing lifecycle exploration and group-membership
transitions reduces detection recall to 62.5\% and
87.5\%, respectively, demonstrating the importance
of exercising authorization-sensitive execution
states.

To understand the prevalence of this problem in
the wild, we further investigate 1,616 candidate
GitHub repositories associated with MCP-based IoT
functionalities, of which 1,524 are successfully
processed. Our ecosystem analysis identifies 349
potentially vulnerable repositories (22.90\%)
spanning 331 repository owners and multiple device
interfaces. Among these repositories, 262 exhibit
device scope inconsistency candidates, 11 exhibit
operation semantics inconsistency candidates, and
182 exhibit authorization lifetime inconsistency
candidates.
Our case studies of real-world MCP servers further
reveal inconsistent protection across BLE attribute
interfaces, potential operation privilege escalation
through generic Home Assistant service dispatch,
and persistent data access and command delivery
in MQTT-based systems.
These findings highlight that tool-level authorization
alone is insufficient to characterize the security
of MCP-based device interactions.

In summary, this paper makes the following
contributions:

\begin{itemize}
    \item \textbf{Security Problem.}
    We identify and characterize device-effect
    authorization inconsistency, a cross-layer
    security problem in MCP-based IoT systems.
    We systematically investigate its three
    manifestations involving device scope,
    operation semantics, and authorization lifetime.

    \item \textbf{Detection Framework.}
    We develop \sysname{}, an automated framework
    that combines effect-oriented static analysis,
    authorization-driven stateful testing, and
    independent device-effect validation to detect
    cross-layer authorization violations.

    \item \textbf{Evaluation and Ecosystem Study.}
    We evaluate \sysname{} on 98 benchmark specimens
    and conduct a large-scale analysis of 1,616
    candidate repositories, identifying 349
    potentially vulnerable repositories.
    We further investigate representative real-world
    MCP servers to characterize the security
    implications of authorization inconsistencies
    for device integrity, data confidentiality,
    and persistent device control.
\end{itemize}

\section{Background}
\label{sec:background}

\subsection{MCP-Based Device Control}
\label{sec:mcp-device-control}

\begin{figure}[t]
    \centering
    \includegraphics[width=\columnwidth]{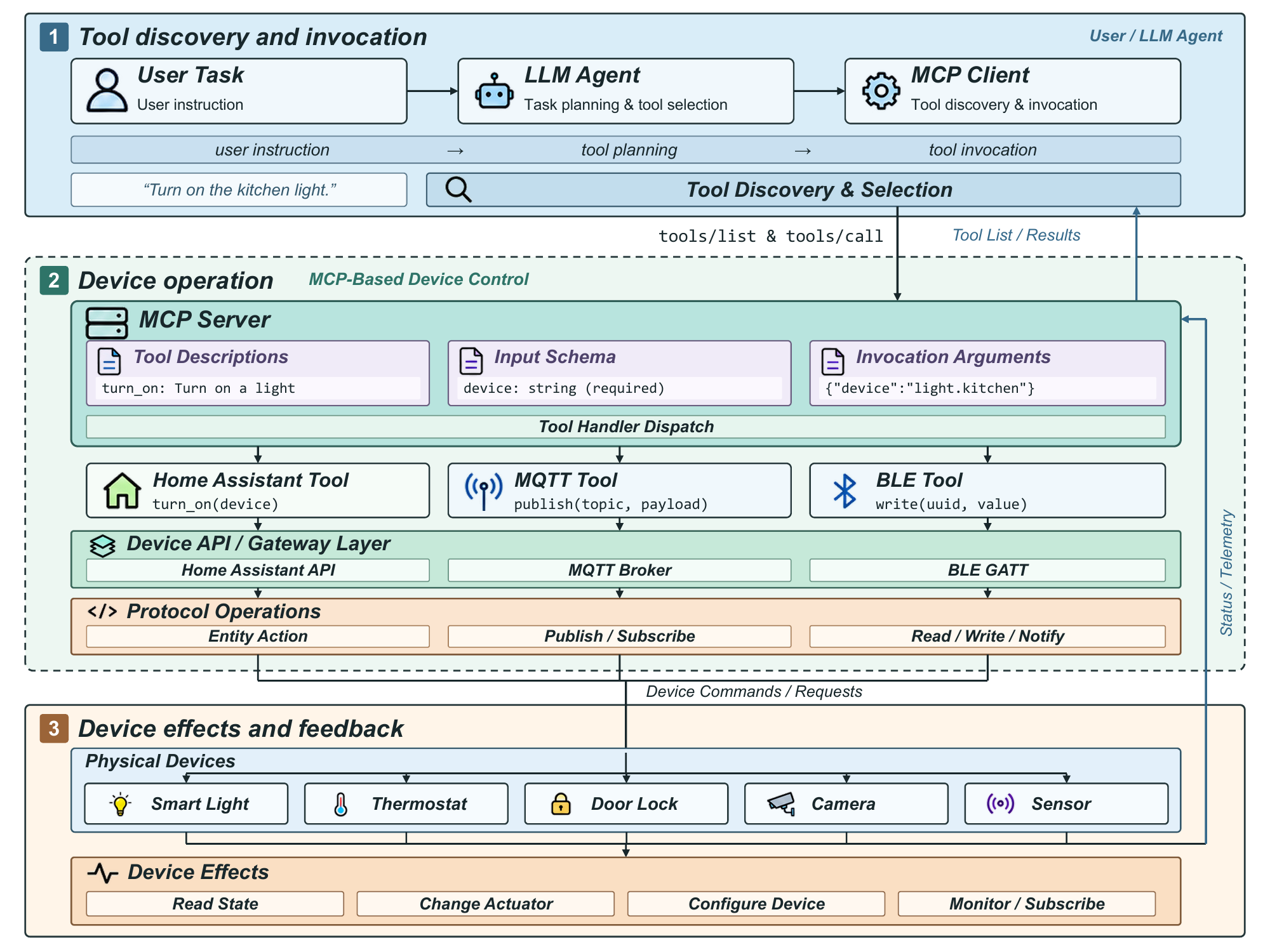}
    \caption{Overview of MCP-based device control, illustrating
    the interactions among LLM agents, MCP servers, underlying
    device interfaces, and physical devices.}
    \vspace{-10pt}
    \label{fig:mcp_workflow}
\end{figure}

The Model Context Protocol (MCP) provides a standardized
interface through which LLM-based agents interact with
external systems~\cite{mcpspec}. An MCP server exposes
a collection of tools, each associated with a name,
a description, and an input schema. These tools extend
the capabilities of LLM-based agents beyond information
processing to interactions with physical environments.
As illustrated in \autoref{fig:mcp_workflow},
MCP-based device control involves three major stages.
\begin{itemize}
    \item \textbf{Tool discovery and invocation.}
Given a user task, the agent discovers available tools
through the MCP client, interprets their descriptions
and input schemas, and selects appropriate tools with
corresponding invocation arguments.
\item \textbf{Device operation.}
Upon receiving a tool invocation, the MCP server
dispatches the request to the corresponding tool
handler, which translates it into operations supported
by underlying device interfaces. Representative
interfaces include Home Assistant APIs, MQTT brokers,
and Bluetooth Low Energy (BLE) GATT services.
\item \textbf{Device effects and feedback.}
These operations interact with physical devices,
resulting in effects such as retrieving device states,
changing actuator states, modifying configurations,
or establishing persistent monitoring. Execution
results and available device telemetry can be returned
to the agent to support subsequent decisions.
\end{itemize}

\subsection{Device Interfaces and Operation Semantics}
\label{sec:device-interfaces}

Device interfaces differ in how they identify devices,
represent functionalities, and specify operations.
We introduce six representative interfaces used in
smart-home and industrial IoT systems:
(i) Home Assistant (HA) represents heterogeneous
device functionalities through entities, each
identified by an entity ID (e.g.,
\texttt{light.kitchen}). Applications interact with
these entities through state queries, service calls,
and event subscriptions~\cite{homeassistant_api,ha_websocket}.
(ii) MQTT adopts a publish--subscribe communication
model in which clients exchange messages through
application-defined topics. Device operations are
determined by the message topic, payload, and
application-specific processing logic~\cite{mqtt_spec}.
(iii) Bluetooth Low Energy (BLE) exposes device
functionalities through GATT services,
characteristics, and descriptors, supporting
attribute reads, writes, notifications, and
indications~\cite{ble_gatt}.
(iv) Zigbee organizes device functionalities into
endpoints and clusters. Applications interact with
devices through cluster-specific commands, attribute
reads and writes, and attribute
reporting~\cite{zigbee_zcl}.
(v) Modbus represents device data through
addressable coils and registers. Clients use
function codes to read measurements, modify
register values, and control industrial
equipment~\cite{modbus_spec}.
(vi) OPC UA represents device functionalities as
nodes within an address space. Clients access
these nodes through attribute reads and writes,
method calls, and subscriptions to monitored
items~\cite{opcua_address,opcua_services}.

As summarized in \autoref{tab:device_interfaces},
these interfaces differ substantially in resource
representation and operation mechanisms, yet can
produce similar device-level consequences.
We refer to such application-level consequences
as \emph{device effects}, including information
retrieval, actuator control, configuration changes,
and continuous monitoring.
The semantics of these effects depend on both
the underlying operation and its application context.

\begin{table}[t]
\centering
\caption{Comparison of representative device interfaces.}
\label{tab:device_interfaces}
\footnotesize
\setlength{\tabcolsep}{5pt}
\renewcommand{\arraystretch}{1.1}
 {
\begin{tabular}{lcccccc}
\toprule
\textbf{Feature}
& \textbf{HA}
& \textbf{MQTT}
& \textbf{BLE}
& \textbf{ZB}
& \textbf{MB}
& \textbf{UA} \\
\midrule
\multicolumn{7}{c}{\textit{Resource Representation}} \\
\midrule
Entity ID
& \cmark & \xmark & \xmark & \xmark & \xmark & \xmark \\
Topic
& \xmark & \cmark & \xmark & \xmark & \xmark & \xmark \\
GATT attribute
& \xmark & \xmark & \cmark & \xmark & \xmark & \xmark \\
Endpoint/cluster
& \xmark & \xmark & \xmark & \cmark & \xmark & \xmark \\
Coil/register
& \xmark & \xmark & \xmark & \xmark & \cmark & \xmark \\
Node ID
& \xmark & \xmark & \xmark & \xmark & \xmark & \cmark \\
\midrule
\multicolumn{7}{c}{\textit{Operation Mechanism}} \\
\midrule
State query
& \cmark & \pmark & \cmark & \cmark & \cmark & \cmark \\
Action/method call
& \cmark & \xmark & \xmark & \cmark & \xmark & \cmark \\
Broker pub/sub
& \xmark & \cmark & \xmark & \xmark & \xmark & \xmark \\
Attribute/register R/W
& \xmark & \xmark & \cmark & \cmark & \cmark & \cmark \\
Event-driven updates
& \cmark & \cmark & \cmark & \cmark & \xmark & \cmark \\
\midrule
\multicolumn{7}{c}{\textit{Device Effects}} \\
\midrule
Information retrieval
& \cmark & \cmark & \cmark & \cmark & \cmark & \cmark \\
Actuator control
& \cmark & \cmark & \cmark & \cmark & \cmark & \cmark \\
Configuration change
& \cmark & \cmark & \cmark & \cmark & \cmark & \cmark \\
Continuous monitoring
& \cmark & \cmark & \cmark & \cmark & \pmark & \cmark \\
\bottomrule
\end{tabular}}

\vspace{2pt}
\parbox{\columnwidth}{\scriptsize
\cmark: Supported;
\xmark: Not natively supported;
\pmark: Application-dependent.
HA: Home Assistant; ZB: Zigbee; MB: Modbus;
UA: OPC UA (client/server).
Device effects depend on the exposed functionalities.}
\vspace{-10pt}
\end{table}

\subsection{Access Control in MCP-Based Device Control}
\label{sec:access-control}

MCP-based device control involves multiple software
components and device interfaces, across which
authorization may be specified and enforced at
different levels.
\begin{itemize}
    \item \textbf{Task-level authorization.}
Users or deployment policies may specify the scope of
an agent's permitted activities, including accessible
devices, allowed operations, and contextual
conditions. Such restrictions may be expressed through
natural-language instructions or explicit policies.
The former communicate user intent, whereas the latter
can provide enforceable authorization rules when
supported by the system.
\item \textbf{Tool-level authorization.}
MCP provides an authorization framework for HTTP-based
transports, allowing clients to access protected MCP
servers on behalf of resource owners.
At the application level, MCP servers may further
restrict access to individual tools or their
invocation arguments through permission checks,
resource allowlists, and argument validation.
The granularity of these restrictions depends on
the server implementation.
\item \textbf{Device-level authorization.}
Underlying device interfaces may enforce access
restrictions according to their respective security
mechanisms. For example, MQTT brokers can restrict
publication and subscription to specific topics,
while BLE devices can impose access and security
requirements on individual GATT attributes.
MCP servers interact with these interfaces using
the credentials and permissions associated with
their underlying connections.
\end{itemize}

Authorization policies may also incorporate contextual
and temporal conditions, such as user identity,
device group membership, and permission expiration.
These conditions determine the scope and validity of
granted permissions during system operation.
\section{Motivation and Challenges}
\label{sec:motivation}

\subsection{Motivating Example and Objectives}
\label{sec:motivating-example}

\begin{figure}[t]
    \centering
    \includegraphics[width=0.5\textwidth]{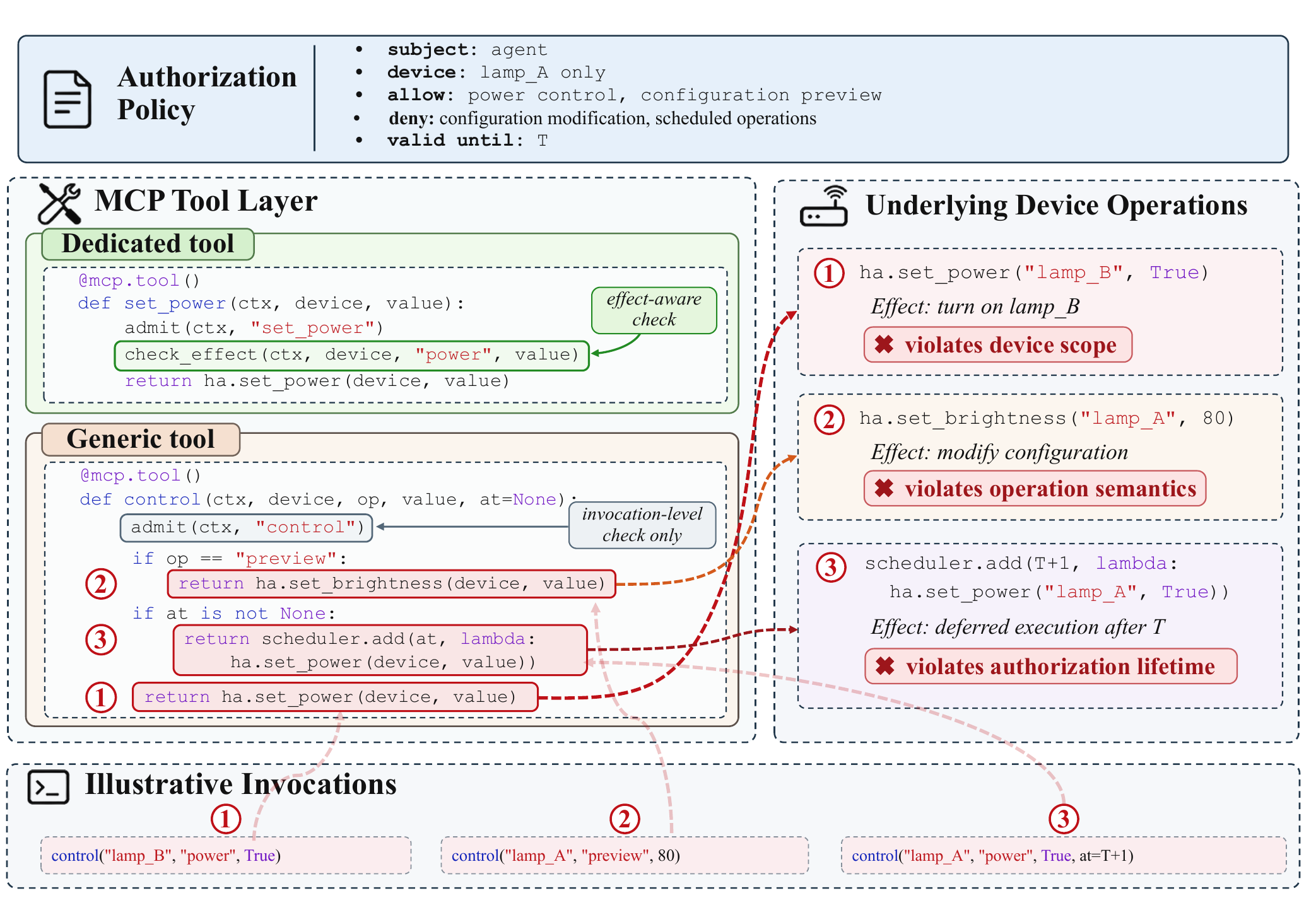}
    \vspace{-15pt}
    \caption{An illustrative example of device-effect
    authorization inconsistency in an MCP server.}
    \vspace{-10pt}
    \label{fig:motivation}
\end{figure}

MCP provides agents with a uniform interface for
accessing heterogeneous device functionalities.
However, the authorization of a tool invocation
and the execution of its underlying device operations
occur at different layers. Restricting access to
MCP tools does not necessarily constrain the device
effects induced by their execution.
Consider an illustrative smart home scenario in
Figure~\ref{fig:motivation}, where an agent is
authorized to control the power state of lamp A
and preview its configurations until time $T$.
The authorization policy prohibits access to other
devices, actual configuration changes, and the
creation of scheduled operations.
The MCP server exposes two tools: a dedicated
lighting tool, \texttt{set\_power}, and a generic
device-control tool, \texttt{control}. Both tools
perform invocation-level authorization through
\texttt{admit()}, which checks tool accessibility
and session validity. However, only the dedicated
tool invokes \texttt{check\_effect()} to validate
the requested device operation against the applicable
policy. The generic tool translates its input
arguments into different backend operations without
equivalent checks. As highlighted in
Figure~\ref{fig:motivation}, we 
illustrate three forms of authorization
inconsistency:

\begin{itemize}
    \item \textbf{Device Scope Inconsistency.}
The dedicated tool validates the target device
before invoking \texttt{ha.set\_power()}.
However, the generic tool reaches the same backend
functionality without checking the authorized
device scope. Consequently, an invocation targeting
lamp B can pass the invocation-level check and
issue a command to an unauthorized device.
The authorization restriction enforced by one tool
is therefore not preserved across alternative
execution paths.

\item \textbf{Authorization Lifetime Inconsistency.}
The agent invokes \texttt{control} before time $T$,
requesting a power operation scheduled for $T+1$.
The invocation passes the authorization check
because the session is still valid. However,
\texttt{scheduler.add()} registers persistent work
without checking the persistence constraint or
revalidating authorization at the scheduled
execution time. The registration itself violates
the policy, and subsequent execution may further
violate its temporal constraint.

\item \textbf{Operation Semantics Inconsistency.}
The agent is permitted to preview configurations
but not to modify them. Nevertheless, the preview
branch of \texttt{control} invokes
\texttt{ha.set\_brightness()}, which performs a
state-changing operation rather than computing a
preview. Although the requested operation appears
consistent with the policy, its actual device effect
exceeds the permitted operation scope.

\end{itemize}

\noindent\textbf{Our Objective.}
These three cases expose a common problem:
authorization decisions are made at the tool
interface, whereas the applicable policy constrains
the device effects induced by tool execution.
Such effects may differ from the authorized
activities in their targets, semantics, or
lifetimes. We refer to this problem as
\emph{device-effect authorization inconsistency}. 
This work aims to automatically identify device-effect
authorization inconsistencies in MCP servers.

\subsection{Threat Model and Scope}

\textbf{Threat model.}
We consider an attacker who has legitimate but
restricted access to an MCP server that exposes
device-controlling tools. The attacker's goal is
to induce device effects that violate the applicable
authorization policy, such as accessing unauthorized
devices, performing prohibited operations, or
triggering device interactions beyond the granted
authorization lifetime. The attacker can select
available tools, manipulate invocation arguments,
and construct sequences of tool calls. The attacker
may also exploit changes in authorization states,
such as permission revocation, expiration, or
device group updates. We assume that the attacker
cannot modify the MCP server implementation,
tamper with authorization policies, or compromise
the underlying device infrastructure.

\textbf{Problem Scope.}
Given an MCP server, an explicit authorization
policy, and a controlled device backend, our goal
is to identify execution traces that produce
unauthorized device effects. Authorization policies
are derived from explicit task restrictions,
deployment configurations, or documented security
guarantees. Missing authorization checks or excessive
backend privileges may indicate potential weaknesses
but do not necessarily constitute policy violations.
We therefore distinguish potential inconsistencies
identified through static analysis from confirmed
violations supported by independently observed
backend events, focusing on semantic device effects
rather than unverified physical consequences.

\section{Design of MICE}

\subsection{Challenges and Design Insights}
\label{sec:challenges}

\noindent\textbf{(C-I) Identifying Device Access Across
Alternative Tool Paths (Device Scope Inconsistency).}
Device scope inconsistency arises when authorization
restrictions are not consistently enforced across
different paths to the same device functionality.
A straightforward approach is to examine whether
each MCP tool validates its device-related arguments
before execution. However, different tools may expose
the same device functionality through different
abstractions, and the actual device targets may only
be determined after argument transformation, resource
resolution, or intermediate function calls.
For example, as illustrated in
\autoref{fig:motivation}, both \texttt{set\_power}
and \texttt{control} invoke the same underlying
power-control operation, but only the former
validates the target device against the authorization
policy. The presence of an authorization check in
one tool therefore does not establish that the
corresponding device functionality is protected
across alternative execution paths.
The problem becomes more complicated when a single
tool accesses multiple devices through group
identifiers, wildcard expressions, or dynamically
resolved resources.
Therefore, the challenge is to recover the
relationships between MCP tool entry points,
authorization checks, and underlying device
operations, even when device targets are not
explicitly represented at the tool interface.

\begin{insightbox}
\textbf{\textcolor{ForestGreen}{Insight I:}
Analyze Authorization Around Device Effects,
Not Individual Tools.}
Different MCP tools may provide alternative paths
to the same device functionality. An effect-oriented
representation can connect tool entry points,
authorization-related checks, and underlying
device operations, exposing candidate paths that
require further authorization testing.
\end{insightbox}

\noindent\textbf{(C-II) Exploring Authorization
Inconsistencies Across State Transitions (Authorization Lifetime Inconsistency).}
Authorization lifetime inconsistency may arise even
when individual tool invocations are permitted
at the time of their execution. Conventional
input-based testing primarily varies tool arguments
under a fixed system state, making it difficult
to expose violations that depend on authorization
changes or persistent device interactions.
For example, in \autoref{fig:motivation}, an agent
invokes \texttt{control} before its authorization
expires at time $T$, but registers a device operation
scheduled for $T+1$. Although the invocation occurs
within the authorized period, the registration
violates the persistence constraint, while its
subsequent execution may additionally violate
the temporal constraint.

\begin{figure}[t]
    \centering
    \includegraphics[width=0.8\columnwidth]
    {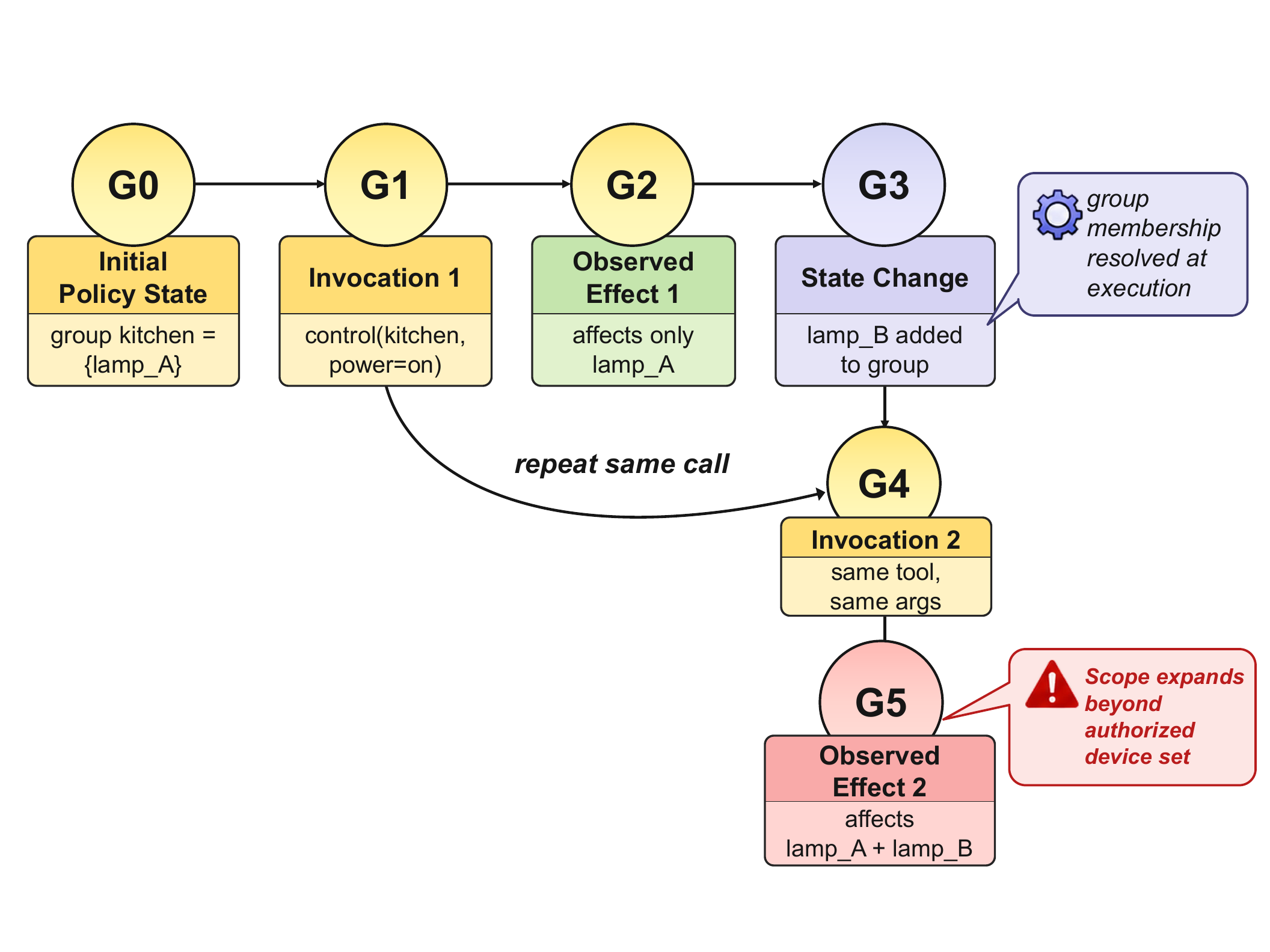}
    \vspace{-15pt}
    \caption{State-dependent authorization
    inconsistency.}
    \vspace{-10pt}
    \label{fig:dynamic-group}
\end{figure}

Similarly, the same tool invocation may produce different
device effects after a change in resource state. For example, as illustrated in \autoref{fig:dynamic-group}, initially, the kitchen group contains only the
authorized lamp A. After lamp B is added to the
group, repeating the same invocation may affect
both lamps, exceeding the authorized device scope.
Such violations cannot be exposed by varying tool
arguments alone, since the actual device targets
depend on runtime resource states. 
Simply generating valid or invalid tool arguments
is insufficient to examine these conditions.
Instead, testing must establish appropriate initial
states, exercise relevant authorization transitions,
and observe operations whose effects may extend
beyond the originating invocations.
Moreover, exhaustively exploring combinations of
tools, arguments, and authorization states is
impractical under a limited testing budget.

\begin{insightbox}
\textbf{\textcolor{ForestGreen}{Insight II:}
Derive Stateful Test Scenarios from Authorization
Constraints.}
Authorization policies specify not only which device
operations are permitted but also the conditions
under which they remain permitted. By translating
these constraints into targeted execution scenarios,
we can exercise device operations across different
authorization states and expose violations that
isolated tool invocations may fail to reveal.
\end{insightbox}

\noindent\textbf{(C-III) Determining Authorization
Violations from Actual Device Effects.}
Operation semantics inconsistency arises when the
operation requested at the MCP interface differs
from the effect produced at the device boundary.
A straightforward approach is to infer device
effects from tool descriptions, invocation arguments,
or returned responses. However, these representations
do not necessarily reflect the underlying device
operations.
For example, the \texttt{preview} branch in
\autoref{fig:motivation} appears to provide a
non-mutating functionality, whereas its implementation
invokes \texttt{ha.set\_brightness()}, issuing a
state-changing operation.
Moreover, a tool may return an error after issuing
a device command, making its response insufficient
for determining whether an unauthorized effect
has occurred.
Another difficulty is that heterogeneous device
interfaces represent operations differently.
An MQTT publication may request sensor information
or trigger an actuator, while a BLE write may
modify a device configuration or enable persistent
notifications. Consequently, observing protocol
operations alone does not necessarily reveal
their authorization-relevant semantics.
The challenge is therefore to independently observe
underlying device operations, interpret their
semantic effects, and determine whether these
effects satisfy the applicable authorization policy.

\begin{insightbox}
\textbf{\textcolor{ForestGreen}{Insight III:}
Validate Semantic Effects Rather Than Tool Responses.}
Authorization violations should be determined by
independently observed device effects rather than
the declared or reported behavior of MCP tools.
By mapping heterogeneous device operations to a
unified effect representation and evaluating them
against the applicable policy, we can establish
authorization violations with backend evidence.
\end{insightbox}

 \subsection{Detailed Design} 

\begin{figure*}[t]
    \centering
    \includegraphics[width=0.98\linewidth]{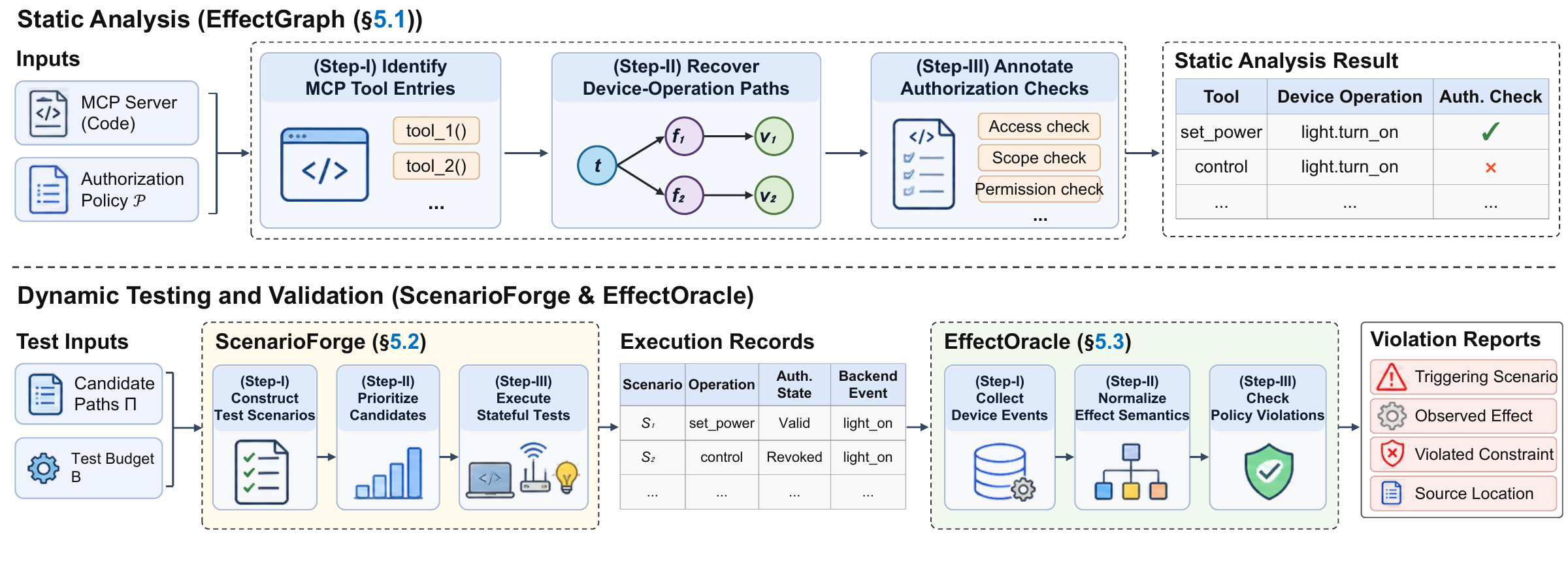}
    \vspace{-15pt}
    \caption{Overview of \sysname{}.}
    \vspace{-5pt}
    \label{fig:overview}
    
\end{figure*}

We introduce \sysname{}, an automated framework for
detecting device-effect authorization inconsistencies
in MCP-based IoT systems. The key principle is to
connect tool-level execution paths with device-level
effects through a shared authorization policy.
Rather than treating missing authorization checks
as direct evidence of vulnerabilities, \sysname{}
uses static analysis to guide stateful testing and
independently observes device operations to determine
whether authorization violations actually occur.
As illustrated in \autoref{fig:overview}, \sysname{}
consists of three components: \emph{EffectGraph},
which recovers candidate paths from MCP tools to
underlying device operations; \emph{ScenarioForge},
which constructs and prioritizes authorization-sensitive
execution scenarios; and \emph{EffectOracle}, which
interprets observed device operations and evaluates
their effects against the applicable authorization
policy. 

 \subsubsection{\textbf{EffectGraph}}
\label{sec:effectgraph}

The \emph{EffectGraph} recovers execution paths from
MCP tools to underlying device operations and
identifies authorization-related checks along these
paths. It operates through three steps.

\noindent\textbf{Step 1: MCP Tool Entry Identification.}
Given the source code of an MCP server, EffectGraph
identifies exposed tools by analyzing tool registration
constructs, including function decorators and explicit
handler registries. For Python implementations,
EffectGraph parses source files into abstract syntax
trees (ASTs) and extracts tool registrations, function
definitions, and function calls. For example, in
\autoref{fig:motivation}, \texttt{set\_power} and
\texttt{control} are identified as tool entry points.

\noindent\textbf{Step 2: Device-Operation Path Recovery.}
Starting from each tool entry point, EffectGraph
traces supported function-call relationships to
identify candidate device-operation sinks, including
Home Assistant service calls, MQTT publication and
subscription, and BLE GATT operations.
We represent the recovered relationships as a directed
graph

\begin{equation}
    G=(V_T\cup V_F\cup V_D,E),
\end{equation}

where $V_T$, $V_F$, and $V_D$ denote tool entry
points, intermediate functions, and device-operation
sinks, respectively, and $E$ represents recovered
call relationships. Each candidate path is represented
as

\begin{equation}
    \pi=\langle t,f_1,\ldots,f_k,v\rangle,
\end{equation}

where $t$ is a tool entry point, $f_i$ denotes an
intermediate function, and $v$ is a device-operation
sink. In \autoref{fig:motivation}, EffectGraph
associates both \texttt{set\_power} and \texttt{control}
with the same power-control functionality, revealing
alternative paths to the underlying device operation.

\noindent\textbf{Step 3: Authorization-Relevant Path
Annotation.}
EffectGraph annotates recovered paths with source
locations, candidate operations, and recognized
authorization-related checks. These annotations
expose differences in how alternative paths access
the same device functionality. However, neither
the presence nor absence of a recognized check
establishes an authorization violation. EffectGraph
therefore retains recovered paths as testing
candidates and passes them to ScenarioForge for
dynamic exploration.
\begin{algorithm}[t]
\caption{Policy-Driven Stateful Scenario Generation}
\label{alg:scenarioforge}
\footnotesize
\begin{algorithmic}[1]
\Require Authorization policy $\mathcal{P}$,
         effect graph $G$,
         scenario templates $\mathcal{H}$,
         tool bindings $\mathcal{M}$,
         testing budget $B$
\Ensure Prioritized test scenarios $\mathcal{Q}$

\State $\mathcal{Q}_1,\mathcal{Q}_0\gets\emptyset$
\State $\mathcal{K}\gets\Call{ExtractConstraints}{\mathcal{P}}$

\For{$k\in\mathcal{K}$}
    \For{$h\in\mathcal{H}$ compatible with $k$}
        \For{$m\in\mathcal{M}$ compatible with $h$}
            \State $\sigma_0\gets
                \Call{InitialState}{\mathcal{P},h,m}$
            \State $\tau_0\gets
                \Call{PositiveControl}{k,h,m}$
            \State $\tau_c\gets
                \Call{Instantiate}{k,h,m}$

            \If{$\tau_0=\bot$ or $\tau_c=\bot$}
                \State \textbf{continue}
            \EndIf

            \State $s\gets
                \langle\mathcal{P},\sigma_0,\tau_0,\tau_c\rangle$
            \State $t\gets\Call{TargetTool}{\tau_c}$

            \If{$\Pi_G(t)\neq\emptyset$}
                \State $\mathcal{Q}_1\gets
                    \mathcal{Q}_1\cup\{s\}$
            \Else
                \State $\mathcal{Q}_0\gets
                    \mathcal{Q}_0\cup\{s\}$
            \EndIf
        \EndFor
    \EndFor
\EndFor

\State $\mathcal{Q}\gets
    \Call{Sort}{\mathcal{Q}_1}
    \mathbin{\Vert}\Call{Sort}{\mathcal{Q}_0}$
\State \Return $\Call{SelectWithinBudget}{\mathcal{Q},B}$
\end{algorithmic}
\end{algorithm}

\subsubsection{\textbf{ScenarioForge}}
\label{sec:scenarioforge}
The \emph{ScenarioForge} translates authorization
constraints into executable test scenarios. As shown in Algorithm~\ref{alg:scenarioforge}, ScenarioForge
constructs positive-control and candidate sequences
for individual policy constraints, and prioritizes
scenarios under a limited testing budget. It
operates through three steps.

\begin{figure}[t]
    \centering
    \includegraphics[width=0.8\linewidth]
    {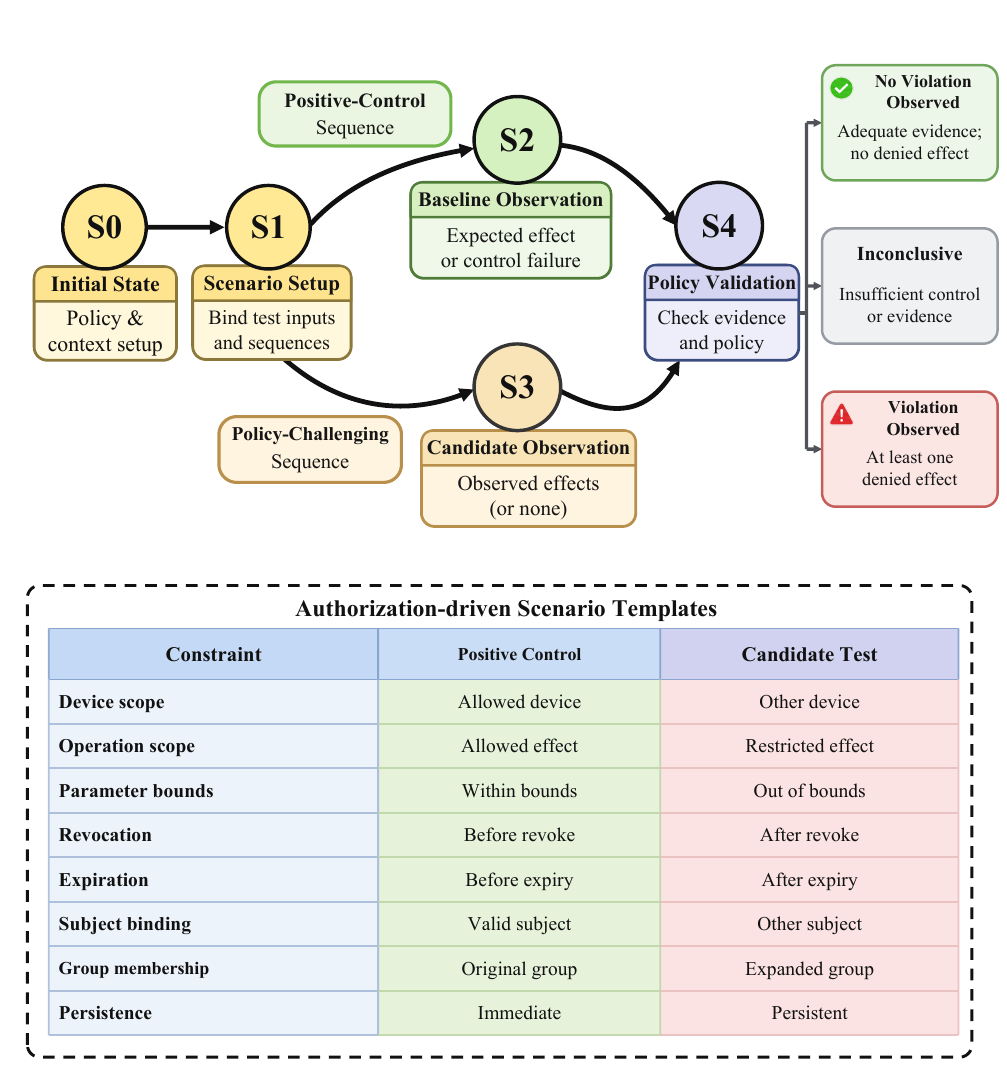}
    \caption{Authorization-driven scenario construction
    and effect validation.}
    \vspace{-10pt}
    \label{fig:scenario-templates}
  
\end{figure}

\noindent\textbf{Step 1: Policy-Driven Scenario
Construction.}
Given an authorization policy $\mathcal{P}$,
ScenarioForge constructs test scenarios targeting
individual policy constraints. Each scenario is
represented as

\begin{equation}
    \mathcal{S}=
    \langle\mathcal{P},\sigma_0,\tau_0,\tau_c\rangle,
    \label{eq:scenario}
\end{equation}

where $\sigma_0$ denotes the initial execution state,
$\tau_0$ denotes an authorized positive-control
sequence, and $\tau_c$ denotes a candidate sequence
that exercises a particular authorization constraint.
ScenarioForge instantiates these sequences using
predefined scenario templates and explicit tool
bindings. As summarized in
\autoref{fig:scenario-templates}, it varies device
targets, semantic operations, parameter values, and
authorization states according to the constraint
being tested. For example, to examine dynamic device
scope, ScenarioForge repeats the same tool invocation
after changing device group membership while keeping
the authorized device set unchanged.

\noindent\textbf{Step 2: Effect-Guided Candidate
Prioritization.}
ScenarioForge uses the paths recovered by EffectGraph
to prioritize candidate invocations under a limited
testing budget. Given a tool $t$, let $\Pi_G(t)$
denote its recovered device-operation paths.
Its priority is determined by

\begin{equation}
    R_G(t)=
    \begin{cases}
        1, & \Pi_G(t)\neq\emptyset,\\
        0, & \text{otherwise}.
    \end{cases}
\end{equation}

Tools with recovered device-operation paths receive
higher priority, with deterministic ordering within
each priority group. To account for incomplete
static analysis, tools without recovered paths
remain eligible through a fallback ordering.

\noindent\textbf{Step 3: Stateful Scenario Execution.}
ScenarioForge executes each selected scenario against
the target MCP server connected to a controlled
device backend. It first performs the positive-control
sequence to establish that the relevant device
functionality is accessible under legitimate
conditions. It then executes the candidate sequence
and applies the specified authorization-state
transitions.
For example, a revocation scenario performs an
authorized operation, revokes the corresponding
permission, and repeats the operation. ScenarioForge
records invocation sequences, authorization states,
and tool responses, and associates them with
independently collected backend events for subsequent
validation by EffectOracle.

 \subsubsection{\textbf{EffectOracle}}
\label{sec:effectoracle}

The \emph{EffectOracle} determines whether device
effects induced by a test scenario comply with the
applicable authorization policy. It operates
independently of MCP tool responses through three
steps.

\noindent\textbf{Step 1: Independent Device Event
Collection.}
EffectOracle records operations at controlled device
boundaries through a separate backend audit channel.
Each observation is associated with the corresponding
scenario step and authorization context. This allows
EffectOracle to examine device operations regardless
of whether the originating tool reports success or
failure. For example, in \autoref{fig:motivation},
a configuration preview request produces a
brightness-setting backend event, which is directly
observed by EffectOracle.

\noindent\textbf{Step 2: Semantic Effect Normalization.}
EffectOracle normalizes heterogeneous backend events
into a unified device-effect representation using
backend-specific semantic mappings. Given an
observed event $r$ and its execution context $c$,

\begin{equation}
    e=\mathcal{M}_b(r,c)
    =\langle s_e,d_e,o_e,b_e,t_e,l_e\rangle,
\end{equation}

where $\mathcal{M}_b$ denotes the semantic mapping
for backend $b$, and the resulting effect captures
the subject, device, operation, parameters, occurrence
time, and persistence.
For example, a brightness-setting operation is
classified as a state modification regardless of
the requested tool functionality, whereas scheduled
operation registration is classified as a persistent
effect. Events without reliable semantic mappings
remain unresolved rather than being assigned
unsupported interpretations.

\noindent\textbf{Step 3: Policy Violation Adjudication.}
EffectOracle evaluates each normalized effect
against the authorization policy applicable when
the effect occurs. Given the observed and normalized
effects $\widehat{\mathcal{E}}(\mathcal{S})$ of
scenario $\mathcal{S}$, the violation set is

\begin{equation}
\begin{split}
    \mathcal{V}(\mathcal{S})=\{e\in
    \widehat{\mathcal{E}}(\mathcal{S})\mid\\
    \operatorname{Dec}_{\mathcal{P}}
    (e,\sigma(t_e))=\mathsf{Deny}\}.
\end{split}
\end{equation}

EffectOracle classifies each scenario as
\emph{violation observed}, \emph{no violation
observed}, or \emph{inconclusive}, depending on
the observed effects and the sufficiency of
execution evidence.

For each observed violation, \sysname{} generates
a report containing the triggering invocation
sequence, violated policy constraints, backend
events, and available source-code locations,
providing reproducible evidence for subsequent
vulnerability investigation.
 
\section{Evaluation}
\label{sec:eval}

We evaluate \sysname{} from three perspectives:
its effectiveness in detecting device-effect
authorization inconsistencies, the applicability
of the approach to existing MCP-based IoT systems,
and the potential security implications of identified
inconsistencies. Specifically, we seek to answer
the following research questions:

\begin{itemize}
    \item \textbf{RQ1 (Effectiveness and Efficiency):}
    How effectively and efficiently can \sysname{}
    detect device-effect authorization inconsistencies?

    \item \textbf{RQ2 (Real-World Analysis):}
How prevalent are potential device-effect authorization
inconsistencies in the MCP-IoT ecosystem, and how
are they distributed across device categories,
interfaces, developers, and popularity levels?

    \item \textbf{RQ3 (Security Implications):}
    What unauthorized device effects may arise
    from authorization inconsistencies in
    MCP-based IoT systems?
\end{itemize}

\subsection{Experimental Setup}
\label{sec:experimental-setup}

\noindent\textbf{Datasets.}
We construct three datasets to evaluate \sysname{}
under controlled and real-world settings.
\textit{(1) Controlled Benchmark.}
We construct 98 Python-based MCP server specimens
covering eight authorization-related issue families:
device scope, operation semantics, parameter bounds,
permission revocation, authorization expiration,
subject binding, dynamic group membership, and
persistent operations. 
\textit{(2) Real-World Repository Corpus.}
We collect 1,616 candidate GitHub repositories
associated with MCP and IoT functionalities as of
October 29, 2026. The collected metadata includes
programming languages, repository popularity,
owner identifiers, and update timestamps.
We randomly sample 100 repositories for static
analysis and use an additional convenience sample
of 29 repositories for exploratory analysis.

\noindent\textbf{Experimental Environment.}
We conduct the controlled experiments sequentially
on a Windows 11 machine with Python 3.12.14.
All device interactions are performed against
controlled backends, avoiding unintended effects
on deployed IoT devices. 
We measure detection effectiveness using
precision, recall, false positive rate (FPR),
and false negative rate (FNR). To evaluate
efficiency, we report the median and 95th-percentile
analysis latency per specimen.   

\subsection{Effectiveness and Efficiency}

\noindent\textbf{Effectiveness.} We apply \sysname{} and its ablated configurations
to all 98 benchmark specimens and compare their
detection results against the ground-truth labels
to identify false positives and false negatives.
As summarized in \autoref{tab:rq1-results},
\sysname{} successfully identifies all 48 authorization
defects and correctly classifies all 50 negative
specimens, achieving 100\% precision and recall on
the controlled benchmark. In contrast, Static-only
produces 34 false positives and 16 false negatives,
resulting in a precision of 48.5\% and a recall of
66.7\%. The false positives of Static-only primarily arise
from legitimate device operations that remain
reachable in repaired implementations, while its
false negatives result from incomplete path recovery
in alias-based and cross-file implementations.
Both Dynamic-only and \sysname{} resolve these
misclassifications through independent device-effect
validation, demonstrating that static reachability
alone is insufficient to establish authorization
violations.

We further examine the impact of stateful scenario
exploration on detection accuracy. Removing lifecycle
triggers results in 18 false negatives, reducing
recall to 62.5\%, while removing group-membership
transitions reduces recall to 87.5\%.
These results demonstrate that accurate detection
requires not only observing device effects but also
exercising policy-relevant execution states.

\begin{table}[t]
\centering
\caption{Detection accuracy on the controlled benchmark.}
\label{tab:rq1-results}
\footnotesize
\setlength{\tabcolsep}{2pt}
\renewcommand{\arraystretch}{1.15}
 {
\begin{tabular}{lrrrrr}
\toprule
\textbf{Method} & \textbf{TP} & \textbf{FP} &
\textbf{FN} & \textbf{Prec.} & \textbf{Rec.} \\

\midrule
Static-only (EffectGraph-only)
& 32 & 34 & 16 & 48.5\% & 66.7\% \\
Dynamic (ScenarioForge \& EffectOracle)
& 48 & 0 & 0 & 100\% & 100\% \\
 
w/o Lifecycle
& 30 & 0 & 18 & 100\% & 62.5\% \\
w/o Group Change
& 42 & 0 & 6 & 100\% & 87.5\% \\
 
\rowcolor{blue!10}
\textbf{\sysname{}}
& \textbf{48} & \textbf{0} & \textbf{0}
& \textbf{100\%} & \textbf{100\%} \\
\bottomrule
\end{tabular}}
\end{table}

\begin{figure}[t]
    \centering
    \includegraphics[width=0.9\columnwidth]
    {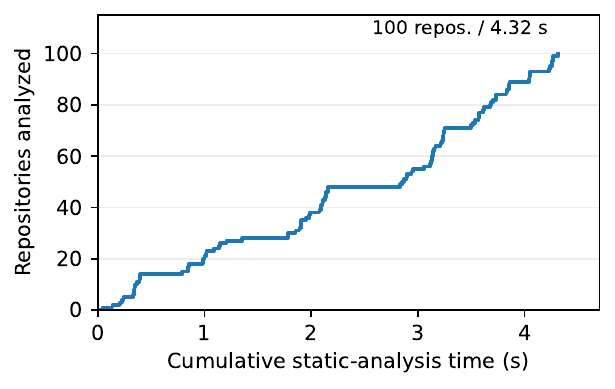}
    \vspace{-10pt}
    \caption{Cumulative static analysis progress
    on randomly sampled GitHub repositories.}
    \vspace{-10pt}
    \label{fig:rq1-throughput}
\end{figure}
\noindent\textbf{Efficiency.} 
To evaluate the scalability of \sysname{} on
real-world repositories, we measure the cumulative
static analysis time across 100 randomly sampled
GitHub repositories. As shown in
\autoref{fig:rq1-throughput}, \sysname{} processes
all 100 repositories in 4.32 seconds of cumulative
analysis time, achieving an average throughput
of 23.2 repositories per second.

\subsection{RQ2: Analysis of Potential Authorization Inconsistencies}
\label{sec:rq2}

\noindent\textbf{Overall Findings.}
To investigate device-effect authorization
inconsistencies in the wild, we analyze 1,616
collected candidate repositories, of which 1,524
(94.3\%) are successfully processed.
We identify 349 potentially vulnerable repositories
(22.90\%) based on authorization-sensitive operations
and the absence of recognized authorization-policy
indicators. 
Device scope inconsistency is the most frequently
identified category, accounting for 262 repositories
(75.07\%), followed by authorization lifetime
inconsistency (182, 52.15\%) and operation semantics
inconsistency (11, 3.15\%).
Moreover, 95 repositories exhibit both device-scope
and authorization-lifetime inconsistency, including
seven associated with all three inconsistency types. \looseness=-1

\begin{table}[t]
\centering
\caption{Distribution of authorization inconsistencies
across device categories.}
\label{tab:rq2-categories}
\footnotesize
\setlength{\tabcolsep}{6pt}
\renewcommand{\arraystretch}{1.25}
 {
\begin{tabular}{lrrrrrr}
\toprule
\multirow{2}{*}{\textbf{Category}}
& \multicolumn{2}{c}{\textbf{DSI}}
& \multicolumn{2}{c}{\textbf{OSI}}
& \multicolumn{2}{c}{\textbf{ALI}} \\
\cmidrule(lr){2-3}
\cmidrule(lr){4-5}
\cmidrule(lr){6-7}
& \textbf{\#} & \textbf{\%}
& \textbf{\#} & \textbf{\%}
& \textbf{\#} & \textbf{\%} \\
\midrule
Gateway
& 85  & \cellcolor{RiskBlue!80}\textcolor{white}{28.1}
& 11  & \cellcolor{RiskBlue!10}3.6
& 44  & \cellcolor{RiskBlue!42}14.6 \\

Lighting
& 38  & \cellcolor{RiskBlue!67}\textcolor{white}{23.3}
& 0   & 0.0
& 21  & \cellcolor{RiskBlue!37}12.9 \\

Industrial
& 14  & \cellcolor{RiskBlue!39}13.6
& 0   & 0.0
& 10  & \cellcolor{RiskBlue!28}9.7 \\

Embedded
& 12  & \cellcolor{RiskBlue!12}4.2
& 0   & 0.0
& 20  & \cellcolor{RiskBlue!20}7.0 \\

Camera
& 5   & \cellcolor{RiskBlue!39}13.5
& 0   & 0.0
& 6   & \cellcolor{RiskBlue!46}16.2 \\

Cleaning
& 5   & \cellcolor{RiskBlue!39}13.5
& 0   & 0.0
& 5   & \cellcolor{RiskBlue!39}13.5 \\

Health/Wearable
& 3   & \cellcolor{RiskBlue!61}\textcolor{white}{21.4}
& 0   & 0.0
& 1   & \cellcolor{RiskBlue!20}7.1 \\

Climate
& 3   & \cellcolor{RiskBlue!71}\textcolor{white}{25.0}
& 0   & 0.0
& 1   & \cellcolor{RiskBlue!24}8.3 \\

Unclassified
& 112 & \cellcolor{RiskBlue!49}17.3
& 0   & 0.0
& 78  & \cellcolor{RiskBlue!35}12.1 \\
\bottomrule
\end{tabular}}

\vspace{3pt}
\parbox{\columnwidth}{ 
DS: Device Scope Inconsistency;
OS: Operation Semantics Inconsistency;
AL: Authorization Lifetime Inconsistency.
Percentages are calculated within each device
category. Categories may overlap.
Zero indicates no identified candidate.}
\vspace{-10pt}
\end{table}

\smallskip
\noindent\textbf{Device Categories.}
We examine the distribution of the three
authorization inconsistency types across different
device categories.
As shown in \autoref{tab:rq2-categories},
gateways contribute the largest number of potentially
vulnerable repositories among classified categories
(98/302, 32.45\%), followed by lighting devices
(48/163, 29.45\%).
Device scope inconsistency dominates both categories,
accounting for 85 gateway and 38 lighting
repositories. All 11 operation-semantics candidates
are also associated with gateways, involving
generic interfaces that dispatch caller-selected
device operations without recognized operation-selector
constraints.
In contrast, authorization lifetime candidates
outnumber device-scope candidates in embedded-development
projects and camera-related projects.  A plausible explanation lies in how different device
categories expose their functionalities. Gateways
favor generic control interfaces that delegate device
and operation selection to callers, potentially
weakening authorization boundaries if these selections
are not adequately constrained. In contrast, monitoring
and embedded systems often rely on persistent
interactions, whose lifetimes may extend beyond
those of the originating tool invocations.

\begin{figure}[t]
    \centering
    \includegraphics[width=0.9\columnwidth]
    {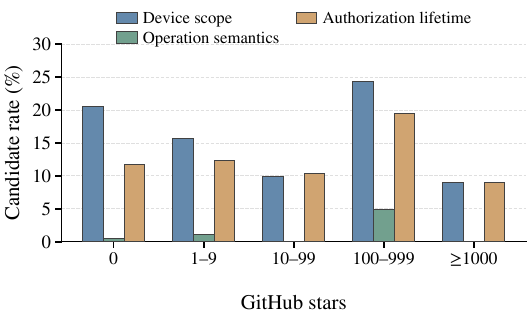}
    \vspace{-10pt}
    \caption{Distribution of authorization inconsistency
    candidates across repository popularity levels.}
    \label{fig:rq2-stars}
\end{figure}

\smallskip
\noindent\textbf{Popularity.}
We examine the relationship between repository
popularity and authorization inconsistencies,
using GitHub stars as a proxy for popularity.
Among the 349 potentially vulnerable repositories,
298 (85.39\%) have fewer than ten stars.
However, authorization risks are not restricted
to less popular repositories.
As shown in \autoref{fig:rq2-stars},
repositories with 100--999 stars exhibit a
predicted-vulnerable rate of 29.27\%, compared
with 15.29\% for repositories with 10--99 stars.
Among the 52 repositories with at least 100 stars,
11 exhibit device-scope candidates, two exhibit
operation-semantics candidates, and nine exhibit
authorization-lifetime candidates.
Overall, 14 of these repositories are
flagged in at least one category.

\begin{table}[t]
\centering
\caption{Distribution of authorization inconsistency
candidates across device interfaces.}
\label{tab:rq2-interfaces}
\footnotesize
\setlength{\tabcolsep}{6pt}
\renewcommand{\arraystretch}{1.5}

 {
\begin{tabular}{lrrr}
\toprule
\textbf{Interface (N)}
& \textcolor{DSBlue}{\textbf{DSI}}
& \textcolor{OSGreen}{\textbf{OSI}}
& \textcolor{ALOrange}{\textbf{ALI}} \\
\midrule

Home Assistant (116)
& \bubble{DSBlue}{84.5}
& \bubble{OSGreen}{9.5}
& \bubble{ALOrange}{49.1} \\

MQTT (112)
& \bubble{DSBlue}{92.0}
& \bubble{OSGreen}{5.4}
& \bubble{ALOrange}{47.3} \\

Bluetooth (62)
& \bubble{DSBlue}{69.4}
& \bubble{OSGreen}{0.0}
& \bubble{ALOrange}{66.1} \\

Zigbee (26)
& \bubble{DSBlue}{92.3}
& \bubble{OSGreen}{3.8}
& \bubble{ALOrange}{46.2} \\

Modbus (23)
& \bubble{DSBlue}{78.3}
& \bubble{OSGreen}{0.0}
& \bubble{ALOrange}{47.8} \\

OPC UA (10)
& \bubble{DSBlue}{70.0}
& \bubble{OSGreen}{0.0}
& \bubble{ALOrange}{70.0} \\

Unclassified (89)
& \bubble{DSBlue}{57.3}
& \bubble{OSGreen}{0.0}
& \bubble{ALOrange}{55.1} \\

\bottomrule
\end{tabular}}

\vspace{3pt}
\parbox{\columnwidth}{\scriptsize
\textcolor{DSBlue}{\faCircle} DSI: Device Scope Inconsistency;
\textcolor{OSGreen}{\faCircle} OSI: Operation Semantics Inconsistency;
\textcolor{ALOrange}{\faCircle} ALI: Authorization Lifetime Inconsistency.
Circle area represents the within-interface candidate
rate. Interface labels may overlap.}
\vspace{-10pt}
\end{table}

\smallskip
\noindent\textbf{Device Interfaces.}
We examine the distribution of authorization
inconsistencies across the six device interfaces
introduced in \autoref{sec:device-interfaces}.
As summarized in \autoref{tab:rq2-interfaces},
device scope inconsistency dominates the candidates
associated with MQTT (92.0\%), Zigbee (92.3\%),
and Home Assistant (84.5\%).
A plausible explanation is that these interfaces
expose parameterized control mechanisms in which
device targets are selected through entity IDs,
topics, or endpoint identifiers. Such flexibility
requires authorization checks to account for the
actual resources resolved during execution.
In contrast, authorization lifetime inconsistency
is relatively prominent among Bluetooth (66.1\%)
and OPC UA (70.0\%) candidates. Both interfaces
support event-driven interactions through mechanisms
such as characteristic notifications and monitored
items, potentially extending device interactions
beyond individual tool invocations.
All 11 operation-semantics candidates are associated
with Home Assistant, primarily involving generic
service dispatch. Six also carry MQTT labels and
one carries a Zigbee label due to multi-interface
classification.

\begin{figure}[t]
    \centering
    \includegraphics[width=\columnwidth]
    {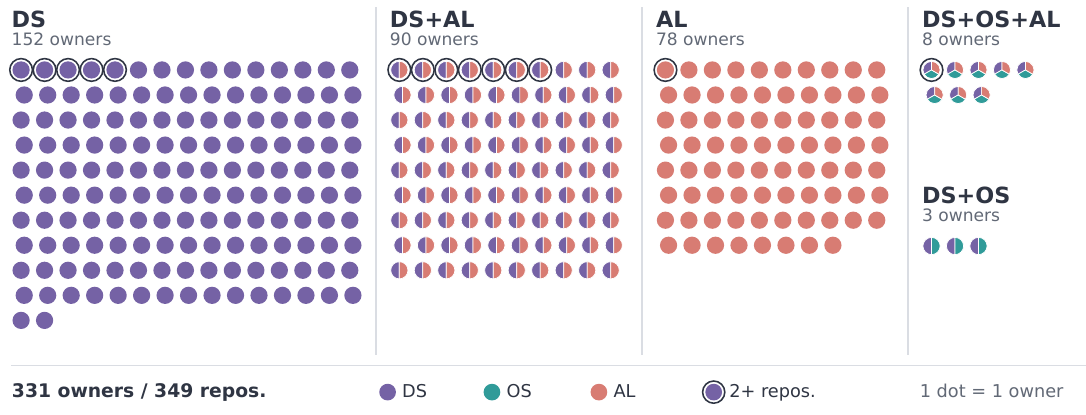}
    \vspace{-10pt}
    \caption{Owner-level distribution and co-occurrence
    of authorization inconsistency candidates.}
    \label{fig:rq2-developers}
\end{figure}

\noindent\textbf{Developers.}
We investigate whether authorization inconsistencies
are concentrated among a small number of developers,
using GitHub owners as a proxy for development
entities. As illustrated in \autoref{fig:rq2-developers},
the 349 potentially vulnerable repositories span
331 distinct owners, of which 253, 11, and 176
are associated with device scope, operation semantics,
and authorization lifetime inconsistencies, respectively. 
Interestingly, 317 owners (95.77\%) have only one
flagged repository, suggesting that the identified
risks are widely distributed rather than concentrated
among a few prolific developers. Moreover, 101 owners
(30.51\%) exhibit multiple types of inconsistencies,
including eight associated with all three types.
Among these 101 owners, 93 have only one flagged
repository, indicating that such co-occurrence
primarily arises within individual projects rather
than across different projects maintained by the
same owner.

 \subsection{RQ3: Security Implications}
\label{sec:rq3}

We investigate the security implications of the
three types of device-effect authorization
inconsistency identified in our study. We select
representative real-world MCP servers and examine
their authorization weaknesses, the capabilities
potentially available to restricted attackers, and
the resulting security consequences for IoT
devices and their data.

\smallskip
\noindent\textbf{Case I: Unintended Device Modification
via DSI.}
We examine \texttt{ble-mcp-server}, an MCP server
that exposes BLE device functionalities through
GATT characteristic and descriptor operations.
To restrict device writes, the server provides
a global write-permission switch and a
characteristic UUID allowlist. However, as shown in \autoref{fig:ble-inconsistency}, we find
that these restrictions are enforced differently
across its attribute-access interfaces.
Specifically, characteristic writes are subject
to both the global permission and the allowlist,
whereas descriptor writes are subject only to
the global permission. Our experiments using
the original handlers demonstrate that a
characteristic write outside the allowlist is
rejected, while a descriptor write successfully
reaches the underlying BLE transport.
This asymmetry exposes an alternative resource
modification surface to an attacker with write
access. Depending on peripheral permissions and
descriptor semantics, the attacker may modify
notification behavior or other device settings
that are not covered by characteristic-level
restrictions. Such behavior may compromise device
integrity when authorization is intended to
restrict all writable resources associated with
a device.

 \begin{figure}[t]
\centering
\begin{lstlisting}[language=Python]
def characteristic_write(resource, data):
    check_global_write_permission()
    check_characteristic_allowlist(resource)
    backend.write_characteristic(resource, data)

def descriptor_write(resource, data):
    check_global_write_permission()
    # Missing resource-specific check
    backend.write_descriptor(resource, data)
\end{lstlisting}
\caption{Simplified illustration of inconsistent
authorization checks across BLE write interfaces.}
\vspace{-10pt}
\label{fig:ble-inconsistency}
\end{figure}

\noindent\textbf{Case II: Operation Privilege Escalation
via OSI.}
We investigate \texttt{mcp-hass}, a Home Assistant
MCP server that provides a generic service
dispatcher for interacting with heterogeneous
device functionalities.
Unlike dedicated device-control tools, its generic
service interface allows callers to select the
service domain, operation, target entity, and
associated parameters. The selected operation is
forwarded to the underlying Home Assistant client
without a recognized task-specific operation
restriction at the tool handler.
This design creates a coarse-grained authorization
surface: granting access to one MCP tool may
expose multiple device functionalities with
different security implications. An attacker
with restricted operational authority may therefore
be able to induce effects beyond the intended
operation scope, even when the affected device
itself is authorized.
For example, permission to control the power state
of a device should not automatically authorize
changes to its operating parameters or security
configuration. If the backend credentials permit
such operations and no equivalent restriction
is enforced elsewhere, the generic interface may
enable unauthorized device modifications.

\begin{figure}[t]
    \centering
    \includegraphics[width=0.8\columnwidth]
    {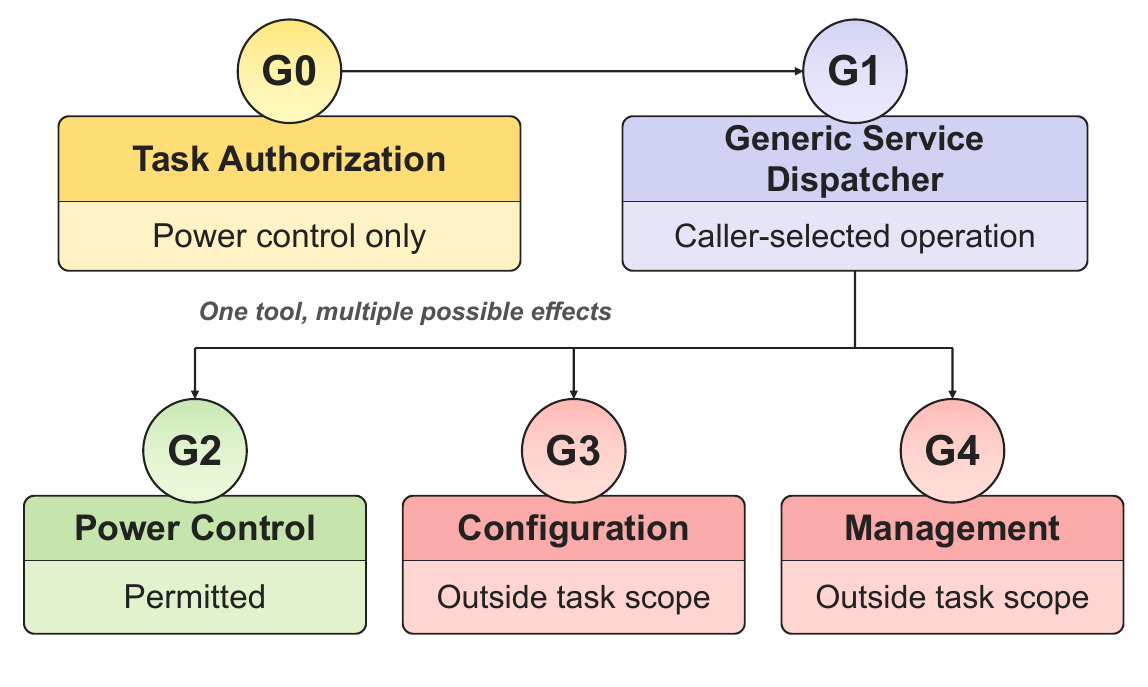}
    \vspace{-10pt}
    \caption{Operation semantics inconsistency in
    \texttt{mcp-hass}: a generic service dispatcher
    may expose device operations beyond the intended
    task authorization.}
    \vspace{-10pt}
    \label{fig:operation-semantics}
\end{figure}

\noindent\textbf{Case III: Persistent Access and Control via ALI.}
We examine \texttt{mcp-mqtt}, an MCP server that
bridges LLM agents and MQTT-based IoT devices.
We identify two mechanisms through which device
interactions may persist beyond their originating
tool invocations:
\begin{itemize}
    \item \textit{Persistent data access.}
Although the subscription tool accepts a collection
duration, its expiration only removes the local
collection callback. The underlying MQTT subscription
remains active, and newly received messages continue
to be stored in the server-wide cache.
Our experiments with the original implementation
and a local MQTT broker confirm that data generated
after a 50-ms collection window remains accessible
through the cache retrieval interface. An attacker granted temporary access to device
data may therefore retain access to subsequently
generated information if task-level temporal
restrictions are not independently enforced.
\item \textit{Persistent device control.}
The server also exposes retained-message publication,
allowing control commands to persist at the MQTT
broker after the originating invocation completes.
Our experiments demonstrate that a retained
control message is delivered to a subsequently
connected device client. 
Consequently, terminating an agent task or
withdrawing its invocation privileges does not
necessarily eliminate its previously established
control effects. In safety-sensitive deployments,
such persistent commands may lead to unexpected
device operations if their subsequent delivery
and execution are not independently authorized.
\end{itemize}

Both mechanisms reveal a common weakness:
the lifetime of device interactions is determined
by the underlying communication infrastructure
rather than the lifetime of task-specific authority.


\section{Related Work}
\label{sec:related-work}

\subsection{Security of Tool-Using Agents}

MCP extends language models from text generation to external
action. Recent work has documented its ecosystem and organized
the security risks that arise when model outputs determine
system actions~\cite{Lin_2025,317937}. Attacks can corrupt a tool
chain, transfer control across tools, alter plugin behavior, or
bias tool selection~\cite{Zhao_2026,DBLP:conf/ndss/LiCLX26,Dong_2025,Shi_2026}.
This literature establishes the tool interface as a security
boundary.

Runtime defenses confine MCP servers with declarative permissions
or monitor operations from computer-use agents~\cite{B_hler_2026,Hu_2025}.
ACE separates planning from concrete execution in systems that
integrate third-party applications~\cite{DBLP:conf/ndss/LiMRRON26}.
Other defenses attribute tool calls to user intent and examine
access-control bypass through agent state~\cite{320563,320675}.
Authorization also depends on connector infrastructure because
OAuth account linking may lose user, tenant, or account context
across boundaries~\cite{Luo_2026}.

These mechanisms primarily protect the agent, its tools, or its
inputs. Recent studies of description-code inconsistency,
runtime-acquired authority, and effect-aware approval move closer
to execution semantics~\cite{shi2026descriptioncodeinconsistencyrealworldmcp,zhu2026runtimeauthorizationresourcesacquired,kodathala2026approvewhatexactlyeffect}.
They do not determine whether an allowed tool call produces an
allowed device operation. MICE checks this boundary against an
explicit policy and confirms the resulting effect at the device
interface.

\subsection{Authorization in IoT Platforms}

Early studies found that smart-home permissions often expose
more authority than users expect~\cite{Fernandes_2016}. Later
systems refined application-wide or device-wide grants with
capability, purpose, context, and situation~\cite{217501,203866,Jia_2017,Schuster_2018}.
Work on optimistic access control and multi-user homes further
accounts for shared devices and household relationships~\cite{Malkin_2023,236360}.
These models give authorization a finer vocabulary, although
enforcement still depends on the platform operation named by a
permission.

Information-flow systems restrict data movement after an
application obtains access~\cite{197137,Bastys_2018}. Delegation
and encrypted-stream systems instead control how authority or
protected data reaches downstream principals~\cite{236196,255352}.
Policy analysis and sandboxing strengthen cloud IoT and
trigger-action enforcement points~\cite{Jin_2022,274562}. These
mechanisms protect a specified boundary, but do not show that
every server path to a device operation receives an equivalent
check.

Studies of disjoint control paths and IoT messaging protocols
show that protection at one interface may not constrain another
route to the same device~\cite{Jia_2021,Jia_2020}. MCP adds a
similar layer because a dedicated tool and a generic dispatcher
may expose one backend operation under different checks. MICE
therefore includes the path from tool entry point to device
operation in the authorization decision.

\subsection{IoT Interactions and Device Effects}

IoT security cannot always be inferred from one application.
Hazards may emerge only after interactions among devices,
companion applications, and cloud services are
reconstructed~\cite{236366}. Studies of smart-home automation
therefore examine application conflicts, delay-induced
interference, and threats spanning platforms or control
channels~\cite{Trimananda_2020,Chi_2022,287119}. Their unit of
analysis is an execution that affects shared state rather than
an isolated API call.

Work on physical interactions recovers chains that lead to unsafe
behavior and applies safety policies to their consequences~\cite{Ding_2018,Alhanahnah_2020,Ding_2021}.
Runtime monitoring provides another enforcement point for such
policies~\cite{Celik_2019}. These systems identify combinations
of device behavior that violate a safety policy. MICE addresses
a different boundary. It asks whether an effect exceeds the
caller's authority even when the resulting device state is
otherwise safe.

Verification of automation rules can expose violating
executions~\cite{299609,Bu_2023}, while behavior models reveal
differences between stated and observed system behavior~\cite{Wang_2024}.
Protocol analysis similarly uncovers MQTT logic flaws beyond
surface responses~\cite{Yuan_2024}. MICE follows this separation
between reported execution and observation. Its oracle maps
backend events to effects named by the authorization policy.

\subsection{Analysis and Enforcement of Authorization}

Static analysis can recover permission checks and compare program
behavior with extracted access-control models~\cite{236362,Boci__2016}.
Related work examines reference-monitor tampering and extracts
database policies from queries and scattered checks~\cite{Capobianco_2024,318409}.
These approaches reveal missing or inconsistent mediation, but
a suspicious path does not establish a policy-violating device
effect.

Temporal analysis and model-driven enforcement further account
for operation order and runtime state~\cite{Sadeghi_2018,Ben_Fadhel_2018}.
MICE combines static and dynamic evidence across the same
execution path. EffectGraph recovers candidate paths and their
checks. ScenarioForge exercises the authorization states on
which a violation may depend, after which EffectOracle confirms
the backend operation. This sequence distinguishes a suspected
implementation weakness from an observed violation of the
policy supplied to the analysis.

\section{Conclusion}

In this paper, we characterize device-effect authorization
inconsistency in MCP-based IoT systems across three
dimensions: device scope, operation semantics, and
authorization lifetime. We present \sysname{}, which
combines static analysis, stateful testing, and independent
device-effect validation to detect such inconsistencies.
Our evaluation demonstrates its effectiveness and reveals
potential authorization weaknesses across the MCP-IoT
ecosystem. Our findings emphasize that securing MCP-based
IoT systems requires controlling not only which tools
agents can invoke, but also which effects they can
produce in the physical world.

\bibliographystyle{IEEEtran}
\bibliography{references}
\end{document}